\documentclass[aps,prl,reprint,superscriptaddress,nofootinbib]{revtex4-2}
\usepackage{amsmath,amssymb,bm,graphicx}
\usepackage{microtype}
\usepackage[hidelinks]{hyperref}
\hypersetup{pdftitle={Identifiability of Stochastic Environments in Extreme-Mass-Ratio Inspirals},
            pdfauthor={Liangyu Luo, Jingxu Wu, and Junyi Zhang}}
\newcommand{\tr}{\operatorname{tr}}
\newcommand{\T}{\mathsf T}
\newcommand{\tc}{\tau_c}
\newcommand{\D}{\mathbf D}
\newcommand{\dd}{\mathrm d}

\makeatletter
\newcommand{\runinsection}{%
  \@startsection{section}{1}{\parindent}{\z@}{\z@}{\normalfont\normalsize\itshape}%
}
\newcommand{\@runin@to@section}[3]{#1#2#3.---}
\makeatother

\begin{document}

\title{Identifiability of Stochastic Environments in Extreme-Mass-Ratio Inspirals}
\makeatletter
\def\@affilcomma#1#2{#1,\,\@fnsymbol{#1}}
\makeatother
\author{Liangyu Luo}
\affiliation{International School, I.M. Sechenov First Moscow State Medical University, Moscow 119048, Russia}
\author{Jingxu Wu}
\affiliation{Faculty of Physics, Lomonosov Moscow State University, Moscow 119991, Russia}
\author{Junyi Zhang}
\affiliation{Faculty of Computational Mathematics and Cybernetics,\\
Lomonosov Moscow State University, Moscow 119991, Russia}

\begin{abstract}
Strong, brief torques and weaker, longer torques can drive the same orbital diffusion.
Can a gravitational waveform distinguish them? For eccentric equatorial Kerr inspirals, we show that fitting the initial actions cancels a term linear in the correlation time $\tc$ in the phase covariance.
For Ornstein--Uhlenbeck forcing at fixed sampling and true diffusion, the Fisher information on $\ln\tc$ is $O(\tc^4)$ as $\tc\to0$.
After fitting the diffusion amplitude, the quartic coefficient survives only if the covariance changes shape. We derive an observable signature in adjacent second differences of the phase and illustrate the degeneracy using simulated LISA data.
\end{abstract}
\maketitle

\runinsection{Introduction}
Gas torques can shift the phase of an extreme-mass-ratio inspiral (EMRI) observed by the Laser Interferometer Space Antenna (LISA)~\cite{Babak,Colpi,Speri,Relativistic}. Black hole spin alters the torque on circular orbits~\cite{Dittmann}, and eccentricity can reverse the energy transfer~\cite{Hegade}. Torque fluctuations can bias estimates of the mean drift~\cite{Copparoni}.

For randomly renewed torques, the phase variance scales with the torque variance times a correlation scale~\cite{Garg}. We ask what information beyond this product survives a fit to a single inspiral.

\runinsection{Phase response and identifiability}
For an equatorial Kerr orbit with specific actions $\bm J=(J_r,L_z)$~\cite{Schmidt,Hinderer}, we retain the secular phase response and neglect direct angle forcing. In coordinate time ($G=c=1$),
\begin{equation}
 \delta\dot{\bm J}=A(t)\delta\bm J+\bm\xi,\qquad
 \delta\dot\Phi_\alpha=\bm g_\alpha^{\T}(t)\delta\bm J .
 \label{eq:linear}
\end{equation}
Here $A$ linearizes radiation reaction and mean disk drift, and $\bm g_\alpha=\nabla_J(m\Omega_\phi+n\Omega_r)$ for harmonic $\alpha=(m,n)$. The effective action forcing is stationary, zero-mean Ornstein--Uhlenbeck noise,
\begin{equation}
 \langle\bm\xi(t)\bm\xi(t')^{\T}\rangle
 =\frac{\D}{2\tc}e^{-|t-t'|/\tc},\quad
 \D=2\tc\bm\Sigma=D\,\D_* ,
 \label{eq:ou}
\end{equation}
with variance tensor $\bm\Sigma$, amplitude $D>0$, and fixed shape $\D_*\succeq0$.
An impulse at $s\le t$ produces the phase response
\begin{equation}
 K_\alpha(t,s)=\int_s^t\bm g_\alpha^{\T}(u)U(u,s)\,\dd u,\quad
 \partial_u U=A(u)U ,
 \label{eq:kernel}
\end{equation}
with $U(s,s)=I$. Stacking the causal kernels at fixed epochs gives $\delta\bm\Phi=\int_0^T K(s)\bm\xi(s)\,\dd s$.

\begin{figure*}[t]
\centering
\includegraphics[width=0.92\textwidth]{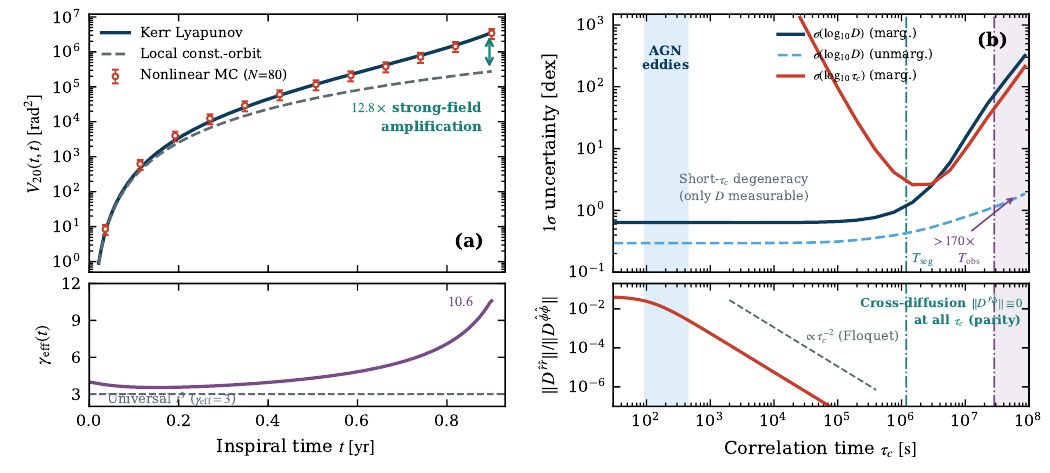}
\caption{(a) Raw $(2,0)$ phase variance and logarithmic slope at $\tc=10$ d. Circles summarize 80 nonlinear runs. (b) Fisher errors (top) and orbit-averaged diffusion ratio (bottom). Shading marks disk times and $\tc>T$. These scans illustrate scale separation and do not test the exponent in Eq.~\eqref{eq:law}.}
\label{fig:limits}
\end{figure*}

\textit{What the orbit fit removes.---}Let $V(\tc)$ denote the raw phase covariance. Extend $K$ by zero outside $[0,T]$ and set $\delta_uK(s)=K(s+u)-K(s)$. At fixed $\D$, Eq.~\eqref{eq:ou} gives
\begin{align}
 V(0)-V(\tc)
 &=\int_{\mathbb R}\!\frac{e^{-|u|/\tc}}{4\tc}\,\dd u
 \int_{\mathbb R}\!\delta_uK\,\D\,\delta_uK^{\T}\dd s \notag\\
 &=\tfrac{\tc}{2}K(0)\D K(0)^{\T}+O(\tc^2).
 \label{eq:raw}
\end{align}
Since $K(T)=0$, only the jump at $s=0$ contributes at order $|u|$. This recovers the fixed-orbit result~\cite{Masoliver}.

A kick at $s=0$ shifts the initial actions. For data $\bm y=X\bm\lambda+\delta\bm\Phi+\bm n$, form the restricted likelihood of $Q^{\T}\bm y$ with $Q$ an orthonormal basis of $\ker X^{\T}$~\cite{Patterson,Timing}. If $X$ spans the columns of $K(0)$, then $H=Q^{\T}K$ vanishes at both endpoints. Its zero extension is continuous with square-integrable derivative for piecewise smooth kernels. The projected signal covariance is
\begin{align}
 S(\tc)&=\int_{\mathbb R}\frac{\dd\omega}{2\pi}
 \frac{\widetilde H(\omega)\D\widetilde H^\dagger(\omega)}
 {1+\omega^2\tc^2}
 \notag\\
 &= S_0-\tc^2 S_2+o(\tc^2),\label{eq:sig}\\
 S_0&=\int_0^T H\D H^{\T}\dd s,\qquad
 S_2=\int_0^T H'\D H'^{\T}\dd s .\notag
\end{align}
For $\theta=\ln\tc$, the multipliers in $(S_0-S)/\tc^2$ and $\partial_\theta S/\tc^2$ are bounded in magnitude by $2\omega^2$. Parseval's identity and dominated convergence give Eq.~\eqref{eq:sig} and $\partial_\theta S=-2\tc^2S_2+o(\tc^2)$ at fixed $D$.

\textit{Fitting the amplitude.---}For independent Gaussian measurement noise with known projected covariance $N$, let $C=N+S$ and $C_0=N+S_0\succ0$. Define $W_j=C_0^{-1/2}S_jC_0^{-1/2}$ with $W_0\ne0$. With $a=\ln D$ we have $\partial_a C=S$. Eliminating $a$ by a Schur complement~\cite{Alsing} gives
\begin{align}
 F_{ij}&=\tfrac12\tr(C^{-1}C_{,i}C^{-1}C_{,j}),\notag\\
 F_{\rm eff}
 &=2\tc^4\min_{b\in\mathbb R}\|W_2-bW_0\|_F^2+o(\tc^4).
 \label{eq:law}
\end{align}
Here $F_{\rm eff}=F_{\theta\theta}-F_{\theta a}^2/F_{aa}$. At fixed true $D$, noise, sampling, and design, its quartic coefficient is positive precisely when $S_2$ is not proportional to $S_0$.

For constant $\bm g$ and $A=0$, fitting initial phase and frequency leaves just one second difference from three equally spaced samples. Varying $D$ can match its variance for any $\tc$, so $F_{\rm eff}=0$ exactly.

\textit{A four-epoch test.---}Four samples spaced by $\Delta$ yield two contrasts $z_i=\Phi_{i+2}-2\Phi_{i+1}+\Phi_i$. Their triangular kernels give, for $d=\bm g^{\T}\D\bm g>0$,
\begin{equation}
 S_0=\frac{d\Delta^3}{6}\begin{pmatrix}4&1\\1&4\end{pmatrix},
 \quad S_2=d\Delta\begin{pmatrix}2&-1\\-1&2\end{pmatrix}.
 \label{eq:test}
\end{equation}
With no measurement noise, $r=\mathrm{Corr}(z_0,z_1)=1/4+9x^2/4+o(x^2)$ for $x=\tc/\Delta$. The sum and difference modes have variances proportional to $1\pm r$, giving
\begin{equation}
 F_{\rm eff}=\frac{(\partial_\theta r)^2}{(1-r^2)^2}
 =\frac{576}{25}x^4+o(x^4).
 \label{eq:coefficient}
\end{equation}

If the variance of independent white phase errors is also free, it and $D$ span both mode variances near $x=0$. The four-epoch information then vanishes.

\textit{Local forces.---}Even for stationary local forcing $\bm f$, action noise $\bm\xi=P(t)\bm f$ generally depends on orbital phase. For local Ornstein--Uhlenbeck forcing, use $HP$ and the local integrated covariance in Eqs.~\eqref{eq:sig} and \eqref{eq:law}. The relevant timescales now include orbital variations in $P$.

On a fixed geodesic with four-velocity $u$, set $t=0$ at pericenter in Boyer--Lindquist coordinates. The comoving radial axis along $\partial_r+u_r u$ projects onto the stationary and axial Killing vectors with odd parity since $u_r$ reverses sign. The tangential axis along $L_z\partial_t+E\partial_\phi$ is even. Since $\dot E=-f_t/u^t$ and $\dot L_z=f_\phi/u^t$ with even $u^t$, the Fourier coefficients $P^r_{Ak}$ and $P^\phi_{Ak}$ are imaginary and real, respectively. In orbit-averaged diffusion~\cite{Fouvry}, a lag-even cross correlation therefore contributes
\begin{equation}
 \sum_k S_{r\phi}(k\Omega_r)
 \operatorname{Re}[(P^r_{Ak})^*P^\phi_{Bk}]=0 ,
 \label{eq:parity}
\end{equation}
since $S_{r\phi}$ is real. Finite windows can retain cross terms. For Lorentzian spectra of fixed variance ratio and common $\tc$, only the tangential projection has a zero mode. The diffusion ratio thus falls as $(\Omega_r\tc)^{-2}$ at large $\Omega_r\tc$.

\begin{figure*}[t]
\centering
\includegraphics[width=0.88\textwidth]{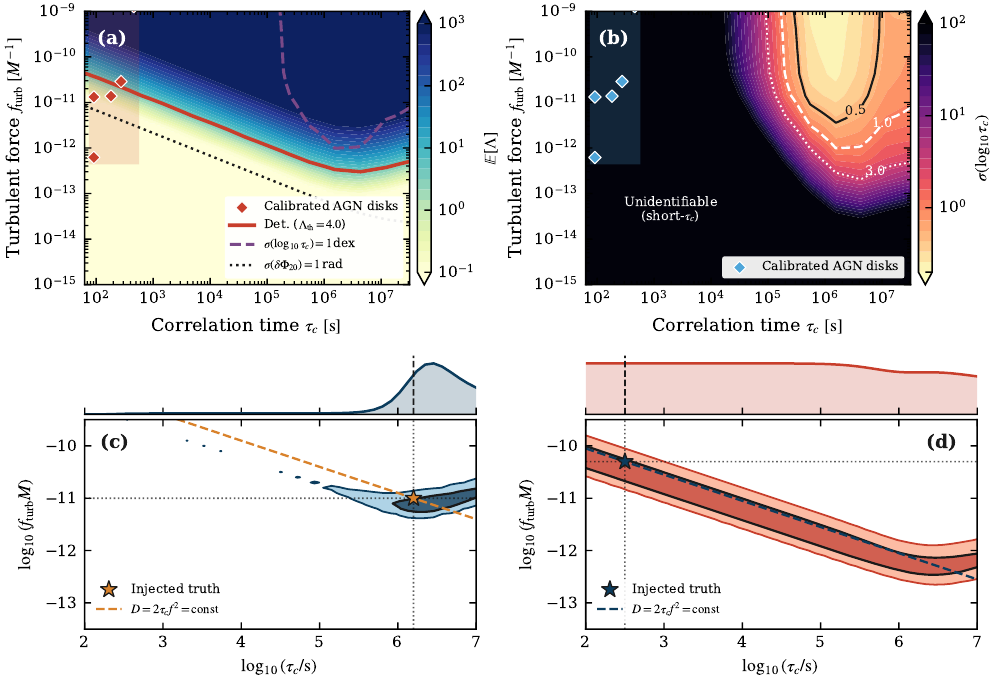}
\caption{(a) Expected likelihood-ratio statistic, empirical threshold (red), 1-rad rms dephasing (dotted), and illustrative disk models (diamonds).
(b) Fisher errors on $\log_{10}(\tc/\mathrm{s})$ in dex.
(c),(d) Individual injections (stars) and 68\% and 95\% credible regions. Dashed lines trace constant diffusion. Upper curves show the marginal densities of $\log_{10}(\tc/\mathrm{s})$.}
\label{fig:injections}
\end{figure*}

\runinsection{LISA illustration}
We evolve a $10\,M_\odot$ body around a Kerr black hole ($M=10^6\,M_\odot$, $a_*=0.9$) for $T=0.9$ yr from $p_0=7.138M$, $e_0=0.3$. The final raw variance reaches 12.8 times its fixed-orbit value (Fig.~\ref{fig:limits}(a)).
We use 117 FastEMRIWaveforms v2.0 amplitudes~\cite{Chapman}, LISA $A,E$ channels, SciRD noise and a four-year Galactic foreground~\cite{Robson,BabakNoise}.
At signal-to-noise ratio 50 we track six harmonics in 24 segments assuming small residuals within each. Fitting both phases, both masses, spin, $p_0$, $e_0$ and mean torque amplitude inflates the local error on $\log_{10}D$ by a factor of 174 at $\tc=1000$ d (Fig.~\ref{fig:limits}(b)).

For twice the maximum restricted log likelihood gain $\Lambda$ over a deterministic model, 200 null trials on a $25\times21$ grid give a 99th percentile of 4.03. Figure~\ref{fig:injections}(a) shows $\langle\Lambda\rangle$. Fisher errors (Fig.~\ref{fig:injections}(b)) can misrepresent global posteriors~\cite{Fantoccoli}.

For injected rms force per unit mass $f_{\rm turb}$, define $\hat D=2(\tc/M)(Mf_{\rm turb})^2$. At $\tc=1.6\times10^6$ s and $Mf_{\rm turb}=10^{-11}$, the lifetime posterior peaks near the injection (Fig.~\ref{fig:injections}(c)). At $316$ s and $Mf_{\rm turb}=5\times10^{-11}$, it follows a ridge of nearly constant $\hat D$ (Fig.~\ref{fig:injections}(d)). Across 30 injections at 316 s, $\log_{10}\hat D=-18.6\pm0.5$ (injected $-18.49$) while $\tc$ remains weakly constrained.

The median log Bayes factor favoring fluctuations is 7.49. A mock first-post-adiabatic error~\cite{Wardell} (1.5 rad secular, 0.05 rad oscillatory) alone gives 6.29.

\runinsection{Conclusions}
Fitting the orbit cancels the linear boundary term. Fitting diffusion absorbs changes in scale. A quadratic change in covariance shape then determines the quartic information on $\ln\tc$. Strong dephasing alone cannot resolve the torque lifetime.

\bibliography{}
\end{document}